%% file: Main.tex
\documentclass[twocolumn,letterpaper]{IEEEAerospaceCLS}  
\usepackage{pgfplots}
\usepackage{soul}
\usepackage{xcolor}
\usepackage{multirow}
\usepackage{array}
\usepackage[]{graphicx}    
\usepackage{amsmath}
\usepackage[colorlinks=true, urlcolor=blue, linkcolor=black, citecolor=black]{hyperref} 
\newcommand{\ignore}[1]{}  
\usepackage{enumitem}
\usepackage{tikz}
\usetikzlibrary{arrows.meta,shapes.geometric,calc}
\usepackage{pgfplots}
\usepackage{adjustbox}

\begin{document}
\title{An Energy Efficient Reconfigurable Edge AI Engine for Autonomous Imaging Satellites}

\author{%
Hitesh B\\ 
National University of Singapore\\
Singapore 117583\\
e1099888@u.nus.edu
\and 
Ankit Srivastava\\
National University of Singapore\\
Singapore 117583\\
eleanki@nus.edu.sg
\and
Sheral Crescent Tissera\\
National University of Singapore\\
Singapore 117583\\
tsheral@nus.edu.sg
\and
Bharadwaj Veeravalli\\
National University of Singapore\\
Singapore 117583\\
elebv@nus.edu.sg
\and
Rajesh C Panicker\\
National University of Singapore\\
Singapore 117583\\
rajesh@nus.edu.sg
\thanks{\footnotesize 979-8-3195-1048-8/27/$\$31.00$ \copyright2027 IEEE. Personal use of this material is permitted.  Permission from IEEE must be obtained for all other uses, in any current or future media, including reprinting/republishing this material for advertising or promotional purposes, creating new collective works, for resale or redistribution to servers or lists, or reuse of any copyrighted component of this work in other works.}              
}

\maketitle

\thispagestyle{plain}
\pagestyle{plain}

\maketitle

\thispagestyle{plain}
\pagestyle{plain}

\begin{abstract}
\textbf{The rapid growth of the small-satellite industry and mega-constellations has increased the need for autonomous spacecraft operations with reduced dependence on ground-based control. Artificial Intelligence (AI) at the edge is increasingly adopted in imaging satellites for onboard data processing and analytics. Convolutional Neural Networks have demonstrated strong capability for Earth observation tasks such as marine surveillance and environmental monitoring. Field-Programmable Gate Arrays (FPGAs) suit small satellites because they offer post-deployment reconfigurability that ASICs lack and lower power consumption than GPUs, within tight size, weight, power, and cost (SWaP-C) budgets. In conventional FPGA deployment, a hardware design is statically loaded onto the Programmable Logic (PL). However, implementing all functions simultaneously consumes more resources and power. Mission-adaptive AI/ML workloads may also require periodic updates, requiring a complete bitstream reload and interruption of FPGA operation. Dynamic Partial Reconfiguration (DPR) addresses this limitation by enabling selected FPGA regions to be reconfigured while the remaining system continues to operate. Prior studies implementing single-region DPR reduce CNN inference power and energy, but the latency overhead and its recovery through heterogeneous multi-slot architectures remain underexplored for small-satellite payloads. In this paper, we present an energy-efficient reconfigurable edge compute engine employing two techniques: 1) limiting the active region of the PL fabric and 2) pipelining tasks at the block level. The proposed technique is validated using a MobileNetV1Lite network for onboard marine vessel classification. Implementation on the AMD Kria KV260 yields an F1 score of 0.867, while achieving an estimated 2.75× reduction in power consumption on the PL compared with a static design. Results establish the viability of energy-efficient, mission-adaptable edge AI engines for autonomous imaging satellites.}
\end{abstract} 
\vspace{-3em}
\tableofcontents
\section{Introduction}
\label{sec:intro}
The global space industry is undergoing rapid growth, driven by advancements in small satellite technologies \cite{yost2024state}, reduced launch costs, and increasing commercial investment. Modern small satellites can generate vast volumes of data from sensors and onboard payloads. However, conventional processing pipelines often introduce substantial latency between data acquisition and actionable insight \cite{laganier}. In these workflows, raw data must first be downlinked to ground stations, ingested by terrestrial servers, processed, analyzed, and subsequently routed to end users. This downlink-dependent bottleneck has created a growing demand for high-performance edge computing capabilities onboard satellites. Consequently, AI and Machine Learning (ML) engines are increasingly being integrated into small-satellite missions to support onboard analytics and autonomous operations \cite{antunes2025fpga}.

Hardware platforms commonly used for edge acceleration include ASICs, GPUs, and FPGAs. Among these, ASICs generally provide the highest throughput per watt. However, ASICs have a fixed hardware architecture that constrains reconfigurability, thereby limiting mission adaptability. In contrast, GPUs and FPGAs support reconfigurability. However, compared with GPUs, FPGAs have emerged as an attractive platform for edge AI acceleration in satellites \cite{mystkowska2025hardware} owing to their low latency, reconfigurability, and superior performance per watt \cite{furano2020towards}. 

As edge computing applications continue to evolve, onboard computational requirements may vary across mission phases, payload modes, and environmental conditions. In conventional FPGA-based systems, a static hardware design is loaded onto the FPGA's PL. When application requirements change, the complete FPGA bitstream must typically be reloaded, interrupting all PL operations during full reconfiguration \cite{vipin2018fpga}. At the same time, deploying complex models like MobileNetV1 directly on the PL requires heavy utilization of PL logic, and this large footprint draws a significant amount of static power increasing total PL power consumption \cite{Perryman}. These limitations reduce operational flexibility and can be undesirable for systems that operate under stringent SWaP-C conditions.

To address these limitations, we propose an energy-efficient reconfigurable edge compute engine leveraging two key techniques: In the first technique, heterogeneous reconfigurable slots are defined on the PL, and complex computational workloads such as Convolutional Neural Networks (CNNs) are partitioned into discrete sub-tasks assigned to these slots. This allows for time-multiplexing hardware resources and reduces power consumption by activating only required regions on PL, in contrast to a fully static design that has all tasks mapped on the PL at once. Now, when additional design constraints and system resources permit, a further optimization can be applied by pipelining the reconfigurable blocks. By employing a programmable AXI4-Stream Switch, the reconfigurable slots can be connected in a pipeline configuration, allowing data to flow directly between stages. This minimizes the need to move partial results back and forth to off-chip memory, thereby improving overall system throughput. 

As a result, small satellites with SWaP-C constraints can adapt to tasks more effectively than was previously feasible with static deployments and at lower power levels. Thus, our primary objective is to optimize the utilization of reconfigurable slots and minimize execution latency through block pipelining, while adhering to hardware resource constraints (LUTs, DSPs, FFs, and BRAM). Finally, the scope of this work focuses on demonstrating an adaptable, energy-efficient edge compute engine to improve the selection of acquired images for downlink rather than addressing domain-specific satellite challenges such as radiation or fault tolerance.



To demonstrate the proposed technique, we employ the MobileNetV1Lite network \cite{neris2022fpga}, a CNN for marine vessel classification based on satellite imagery. The network was trained on MASATI v2 dataset\cite{gallego2018automatic} which provides colored satellite imagery of marine environments. The CNN kernels are designed using High-Level Synthesis (HLS) tools which produce AXI-stream compliant IP. Finally, the complete and partial bitstreams are generated via the Dynamic Function eXchange\cite{xilinx_ug909} flow targeting a KV260 Development Kit.

\begin{figure}[htbp]
\centerline{\includegraphics[scale=0.22]{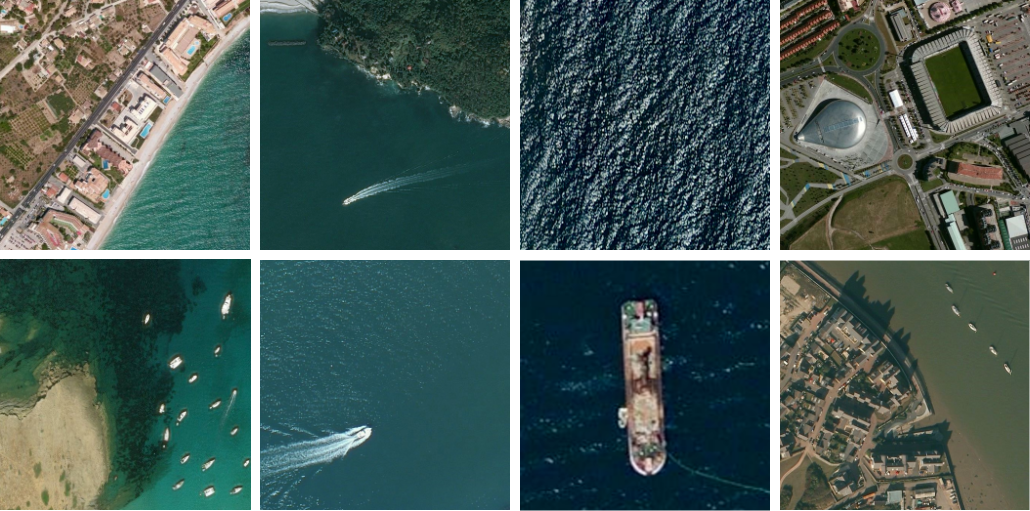}}
\caption{Samples from MASATI v2 dataset}
\label{data_subset}
\end{figure}

The main contributions of this paper are:
\begin{enumerate}[
    label=\arabic*),
    leftmargin=2.8em,
    labelwidth=1.5em,
    labelsep=0.5em,
    align=left,
    itemsep=0pt,
    parsep=0pt,
    topsep=3pt
]
    \item \textbf{Architecture:} constrained heterogeneous dual slot architecture to limit the active PL to minimize throughput overhead and reduce the power demand of the satellite’s onboard edge-processing system.
    \item \textbf{Formulation:} A slot-assignment formulation, that maps layers to heterogeneous reconfigurable slots so consecutive layers can be pipelined across reconfigurable blocks.
    \item \textbf{Evaluation:} A hardware evaluation comparing static, single-slot DPR and dual-slot DPR implementations of MobileNetV1Lite for marine vessel classification.
\end{enumerate}

Through these contributions, we showcase that energy-efficient reconfigurable edge engines are a promising solution for resource-constrained small-satellite applications, addressing the timely challenge of meeting rapidly growing onboard AI/ML processing demands under stringent power and energy constraints.

The remainder of this paper is organized as follows. Section \ref{sec:background} provides background and prior works related to DPR. Section \ref{sec:Application Development} discusses the details about CNN implementation in software. Section \ref{sec:design method} discusses two key techniques leveraged in compute engine design along with DPR flow for hardware. Section \ref{Sec:HW_design} describes the proposed reconfigurable system design. Section \ref{sec:hardware eval} presents the experimental results of the proposed method in terms of inference times, resource utilization, and compares them against a traditional static design implementation. Finally, in Section \ref{sec:conclusions} we conclude the paper and outlines directions for future work. 

\section{Background and Related Works}
\label{sec:background}
Partial Reconfiguration (PR) has been used across various applications from data centers to edge devices\cite{fowers2018configurable},\cite{garcia2009exploiting}. The use of DPR in small-satellite missions has also been investigated \cite{osterloh2009dynamic},\cite{austin2025dynamically} for tasks ranging from data handling to on-board data processing, to harness full capability of FPGAs.

In AMD FPGAs DPR is enabled through Dynamic Function eXchange (DFX)\cite{xilinx_ug909}. DFX is an advanced FPGA configuration technique offered by AMD that enables reconfiguring specific regions of the FPGA without interrupting the rest of the system. In contrast to the traditional FPGA configuration flow, where any changes to the co-processors require reloading the entire bitstream, Partial Reconfiguration (PR) modifies only a portion of the PL fabric. To avoid any unexpected impacts to the rest of the system during reconfiguration, a dedicated IP, known as DFX Decoupler\cite{amd_pg375_dfx_decoupler_intro} is employed to isolate the reconfigurable region from the rest of the system.

The use of DPR to accelerate applications has been explored in \cite{li2024partial}, where the authors instantiate a single reconfigurable region and schedule tasks sequentially. The authors sequence the layers of ResNet-18 through a single reconfigurable region, reducing power by 3.2$\times$ and energy by 2.7$\times$ relative to a static design, at the cost of a 17.5\% increase in execution time. Because a single region cannot execute successive layers concurrently, this latency penalty is inherent to the approach.

An alternative approach, introduced in \cite{dhar2021dml},instantiates multiple uniformly sized reconfigurable slots and uses an Integer Linear Programming (ILP)-based scheduler to map tasks to slots and pipeline them across the entries of a batch. However, the slots exchange data only through a global AXI interconnect and DRAM, so every task-to-task transfer requires a DRAM write followed by a read. Furthermore, the use of uniformly sized slots does not accommodate the diverse resource requirements of space-processing applications.


To address the limitations of uniform sizing, reconfigurable slots of varying sizes can be employed. For instance, the method proposed in \cite{gu2025versaslot} involves reconfigurable slots of two different sizes to improve resource utilization. However, the power-performance trade-off associated with such DPR architectures is particularly important for small-satellite platforms, where on-board processing must operate under stringent power and resource constraints. This work therefore investigates the use of heterogeneous reconfigurable slots specifically from the perspective of power-efficient on-board processing for small satellites.

To this end, an 18-layer CNN is partitioned into multiple hardware IP cores and mapped to either large or small reconfigurable slots based on their resource requirements. Block-level pipelining allows consecutive layers to be chained through an AXI4-Stream switch, reducing the frequency of DRAM access and improve processing throughput. The resulting architecture is evaluated in terms of PL power consumption, energy consumption, resource utilization, and inference latency to quantify the power-performance trade-off for small-satellite applications.

\input{pr-flow}

\section{Application Development}
\label{sec:Application Development}
\subsection{CNN Architecture}
Convolutional Neural Networks (CNNs) are a popular choice for target detection and image classification applications. They are also highly flexible, as a particular CNN architecture can be reused for various applications. The rationale behind choosing MobileNetV1Lite is that it provides an optimal trade-off between detection accuracy and computational efficiency, making it the best fit for hardware implementation \cite{neris2022fpga}. In this work, we used the MASATI v2\cite{gallego2018automatic} dataset, which contains 7,337 color satellite images of diverse physiographic features and is widely used to evaluate vessel detection algorithms. Fig.\ref{data_subset} presents a representative subset of images sampled from the dataset. The distribution of the training, validation, and test sets is 80\%, 10\%, and 10\%, respectively. Once the dataset was acquired, the model was trained to achieve approximately 91.2\% accuracy, and the resulting weights were extracted for the hardware design.

\subsection{Generation of HLS Kernels}
\label{hls}
Once the CNN model parameters are obtained the IPs for subtasks are described. The different layers of the CNN were described using HLS tools. HLS tools use programming languages such as C/C++ that enable the designer to describe a module/system at a behavioral level, reducing the design effort. HLS also helps to verify the design faster and easier than using RTL simulation tools. The interface of every IP is made AXI-Stream compliant which is a simple interface using a two-way handshake when moving data between co-processors, from memory to co-processors and vice versa. The arithmetic operations were implemented in 16-bit fixed-point format with an 8-bit integer part and an 8-bit fractional part (8.8 format). When implementing algorithms on FPGA fixed-point format is generally better than floating point in terms of implementation, efficiency, speed, and resource utilization.

\section{Design Methodology}
\label{sec:design method}

\input{2PR_reconfig}

\subsection{PR Region Definition}
As discussed in Section \ref{sec:intro}, implementing emerging edge-computing applications as a static design can be challenging on FPGAs due to SWaP-C constraints. To enable DPR-based execution, the target application is therefore partitioned into discrete hardware sub-tasks. In this work, each layer of the CNN is treated as an individual sub-task and implemented as a separate HLS module.

In parallel with application partitioning, the dimensions of the reconfigurable regions must be determined, as they define the PL resources available for deploying each sub-task. Restricting the active hardware to these predefined regions constrains the amount of PL resources that can be utilized at a given time, thereby contributing to reduced PL power consumption. In this work, the reconfigurable slots are configured with a 2:1 Big-to-Small resource ratio, providing two heterogeneous slot sizes for accommodating CNN layers with different resource requirements. The resources allocated to each PR region are summarized in Table \ref{PR_resource}. These resource constraints are subsequently used as design guidelines during HLS development to ensure that each hardware sub-task satisfies the resource limits of its target reconfigurable slot.

An additional benefit of partitioning the application into smaller hardware sub-tasks is the reduction in design complexity of individual HLS modules. This allows HLS optimizations, such as pipelining and resource directives, to be applied and tuned independently for each module. Consequently, the implementation provides finer control over the resource--performance trade-off of individual CNN layers, facilitating higher throughput while ensuring efficient utilization of the available reconfigurable slots.

\begin{table}
\centering
\caption{Resources of reconfigurable regions}
\label{PR_resource}
\begin{tabular}{|c|c|c|c|c|}
\hline
\textbf{} & \textbf{LUT} & \textbf{FF} & \textbf{DSP} & \textbf{BRAM} \\
\hline\hline
Big slot & 16184 & 32368 & 288 & 48 \\
\hline
Small slot& 8024 & 16048 & 144 & 24 \\
\hline
\end{tabular}
\end{table}

\subsection{Slot Allocation and Block-Pipelining}

Once the netlist is generated for all the tasks, the resources utilized by each sub-task (FFs, LUTs, BRAMs, and DSPs) will be provided as input to an optimization model solved using Gurobi 13.0.1 {\cite{gurobi2026}}. The formulation adopted is a Binary Quadratic Optimisation, where each sub-task is mapped to a region subject to resource feasibility, while penalising consecutive sub-tasks that share a region. Minimising same-region adjacencies maximises the number of layer pairs eligible for block-level pipelining.

Let $\mathcal{L} = \{1,\ldots,L\}$ denote the CNN sub-tasks (layers), $\mathcal{P} = \{B,S\}$ the Big and Small reconfigurable partition regions, and $\mathcal{R} = \{\mathrm{LUT}, \mathrm{FF}, \mathrm{DSP}, \mathrm{BRAM}\}$ the resource types. Let $u_{l,r}$ be the post-HLS usage of resource $r$ by layer $l$, and $C_{p,r}$ the capacity of partition region $p$ in resource $r$.

The binary decision variable is
\begin{equation}
\begin{aligned}
x_{p,l} &\in \{0,1\},\\
x_{p,l}=1 &\iff \text{layer } l \text{ is mapped to region } p.
\end{aligned}
\label{eq:mapping}
\end{equation}

where each layer is mapped to exactly one region
\begin{equation}
\begin{aligned}
\sum_{p \in \mathcal{P}} x_{p,l} = 1,
\qquad \forall\, l \in \mathcal{L}.
\end{aligned}
\end{equation}

and a layer must fit within the region it is mapped to, for every resource type: 
\begin{equation}
x_{p,l}\,u_{l,r} \leq C_{p,r},
\qquad
\forall\, p \in \mathcal{P},\; l \in \mathcal{L},\; r \in \mathcal{R}.
\label{eq:resource_constraint}
\end{equation}

Because the regions are time-multiplexed, at most one layer occupies a region at any instant, so the capacity constraint applies per layer. And finally, the solver minimizes the number of consecutive layers mapped to the same region:

\begin{equation}
\min \sum_{p \in \mathcal{P}} \sum_{l=1}^{L-1}
x_{p,l}\,x_{p,l+1}
\label{eq:objective}
\end{equation}

Together, (\ref{eq:mapping})--(\ref{eq:objective}) form a binary quadratic
program, which is solved with Gurobi~13.0.1~\cite{gurobi2026}. For MobileNetV1Lite, the mapping allows 6 layer pairs to be chained, so 6 of the 17 layer-to-layer transitions skip off-chip data movement; at most 9 are possible with two slots, since each chained pair occupies both slots.

When layers $l$ and $l+1$ are mapped to different regions, they can be chained through the AXI4-Stream switch and executed as a two-stage pipeline, so the intermediate feature map between them stays on-chip rather than making a round trip through DDR. Layers that cannot be chained are executed sequentially, with intermediate results stored in DDR.

\subsection{DPR flow}
As described earlier, the CNN is decomposed into a sequence of layer-level sub-tasks, and execution proceeds sequentially across the network layers. Based on the mapping produced by the solver, the runtime determines whether two consecutive layers can be deployed across the Big and Small reconfigurable slots, thereby enabling block-level pipelining.

Upon completion of the currently configured layer or layer pair, the ARM processor in the Processing System (PS) initiates partial reconfiguration for the next sub-task. On the Zynq UltraScale+ SoC, the partial bitstreams are transferred to the PL through the Processor Configuration Access Port (PCAP). For a full bitstream size of 7.8~MB, a configuration throughput of 523~MB/s was measured at a PCAP clock frequency of 200~MHz. Similarly, in this work the reconfiguration of the Big slot which is 1.4 MB in size takes 2.6 ms and for the small slot which is 0.7 MB in size takes 1.3 ms.

Before loading the partial bitstreams for the subsequent layer or layer pair, the intermediate feature maps are transferred to off-chip DDR memory because the available on-chip memory is insufficient to retain all intermediate data across reconfiguration. The feature maps are transferred between the PL and DDR memory through AXI DMA. Following partial reconfiguration, the required intermediate feature maps are transferred from DDR memory to the newly configured hardware module for subsequent processing. This reconfiguration and data-transfer sequence is repeated until all CNN sub-tasks have completed execution. The overall DPR execution flow is illustrated in Fig.\ref{fig:dpr_flow}.

A further challenge arises in the context of satellite imagery. Modern satellite platforms employ high-resolution sensors that generate very large images, often exceeding the memory available on the programmable logic (PL). For example, the $\phi$-Sat 1 demonstration reports preprocessed image dimensions of 1152 $\times$ 1152 pixels with three bands \cite{Giuffrida2022The}. In such cases, direct CNN inference on an entire image is impractical due to intra-layer memory constraints on the FPGA. For the same reasons, in this work we process 256 $\times$ 256 RGB images.

For such images, in a conventional partially reconfigurable execution scheme, these tiles are processed sequentially, with each tile incurring both reconfiguration and off-chip memory access overheads. Consequently, these overheads can constitute a substantial portion of the total inference latency. To mitigate this issue, our approach processes multiple tiles consecutively after a given sub-task has been configured on a reconfigurable slot. This enables the reconfiguration cost to be amortized across multiple tile inferences, thereby improving overall execution efficiency.


\section{FPGA Implementation}
\label{Sec:HW_design}

The system design for our proposed method is depicted in Fig.{\ref{fig:system_architecture}}. The partial bitstreams are initially present on the SD card and are read to the DDR memory based on the task to be executed. The reconfiguration is performed through the Processor Configuration Access Port (PCAP). 

The floor-planning of the reconfigurable regions was conducted manually, with the deliberate design choice to include two reconfigurable regions of differing sizes. The primary objectives were to optimize the utilization of the reconfigurable slots and pipeline two consecutive sub-tasks to minimize the latency. The resource counts within each reconfigurable slot (LUTs, FFs, DSPs, and BRAM) were used as inputs to the optimization model for the purpose of allocating a reconfigurable slot to each sub-task. 

The AXI4-Stream Switch IP {\cite{axi4stream_switch}} enables low-latency interconnection of AXI4-Stream masters and slaves, facilitating fast routing between reconfigurable slots and static system components. Switch configurations can be adjusted to pipeline reconfigurable slots. DFX decouplers are used to isolate reconfigurable slots from the rest of system during reconfiguration to avoid any unintended behaviors from those slots. The AXI DMA engine provides an interface to the Double Data Rate (DDR) memory. It fetches the initial input image from DDR into the reconfigurable slots. It also writes intermediate results back to DDR prior to safe reconfiguration of the slots for subsequent tasks. This is also significant, in case a situation arises that requires pausing the tasks, these intermediate results can be moved to non-volatile memory and restored to resume the task.

\section{Hardware Evaluation}
\label{sec:hardware eval}
\subsection{Experimental Setup}

The proposed architecture was implemented and evaluated on AMD's Kria KV260 development platform. The hardware design was synthesized and implemented using Vivado 2024.1, while the software application executing on the ARM PS was developed using Vitis 2024.1. The reported PL power values were obtained from the Vivado's post-implementation power analysis. Energy was computed from the estimated PL power and the measured inference time, including the DMA transfer intervals. The inference time was measured on the ARM PS and represents the end-to-end execution time, including both DMA data transfers and PR overhead.

\subsection{Static Design Implementation for Benchmarking}


A static implementation was first developed as a baseline to evaluate the power-throughput trade-off. In this design all the layers of the CNN are pipelined to achieve the maximum throughput. The static design sustains one tile every approximately 6.8 M clock cycles, compared with approximately 11.2 M cycles for the dual-slot DPR design, i.e., the static pipeline is about 1.66× more efficient per cycle. This advantage is smaller than the depth of the pipeline would suggest because all 18 layers must fit on the PL simultaneously. The full-parallelism kernels do not fit on the KV260 simultaneously, so several layers had to be implemented with reduced unroll and array-partitioning factors in the static design, whereas in the reconfigurable slots each layer has the full slot available. In addition, the static design closes timing only at 130 MHz due to routing congestion, whereas the DPR designs operate at 200 MHz. The 1.54× clock-frequency advantage therefore offsets most of the per-cycle advantage of the static pipeline, resulting in an overall inference-time difference of only 8.0\%.

\begin{figure}[htbp]
\centerline{{\includegraphics[scale=0.14]{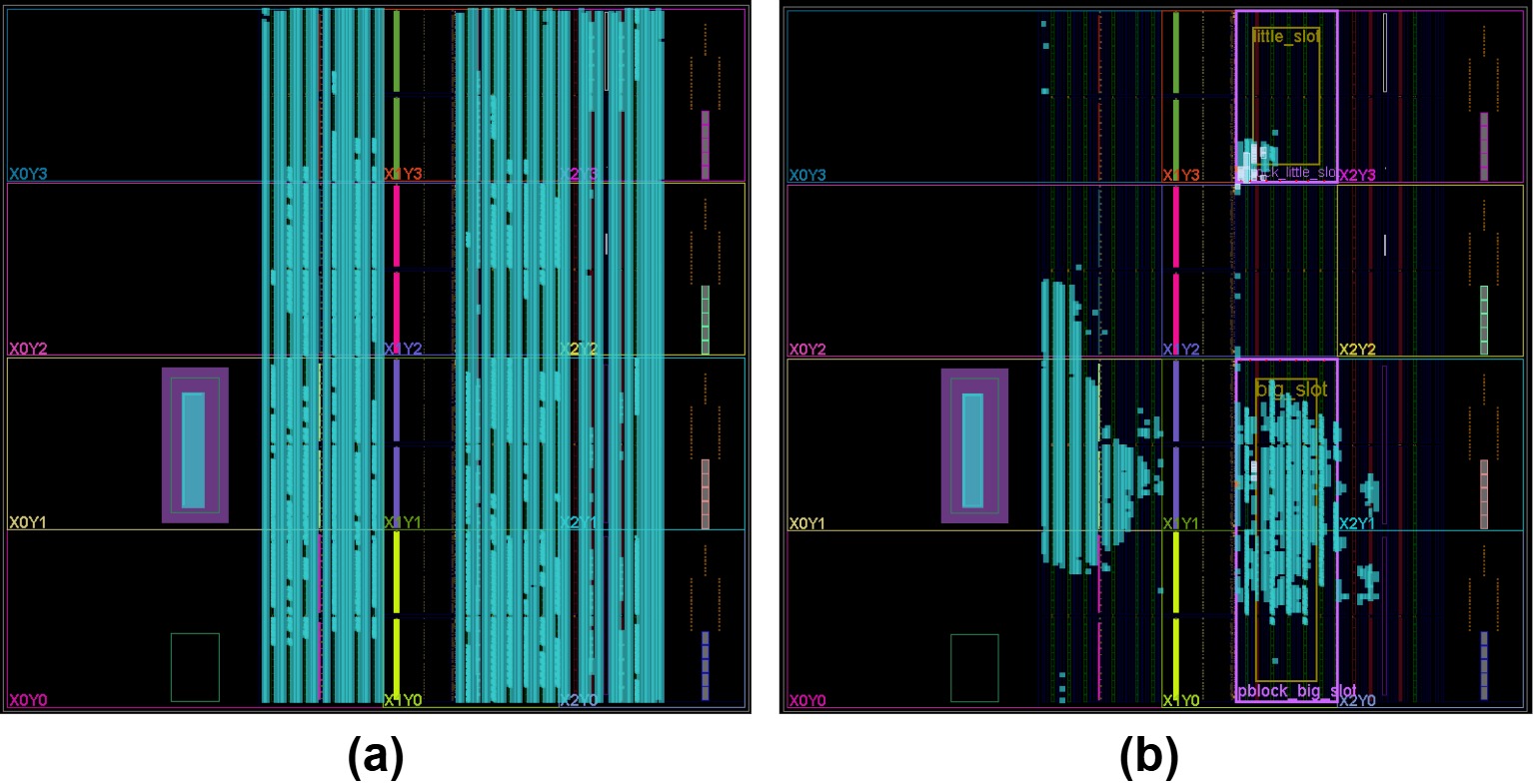}}}
\caption{Floorplan of (a) Static (b) Dual slot Design on FPGA.}
\label{Floorplan}
\end{figure}

The corresponding FPGA floorplans are shown in Fig.~\ref{Floorplan}, where the static implementation in Fig.~\ref{Floorplan}(a) occupies a substantially larger portion of the PL fabric than the dual-slot DPR implementation in Fig.~\ref{Floorplan}(b). The dense utilization of the PL fabric in the static implementation increases placement and routing complexity, thereby limiting the achievable clock frequency. Therefore, DPR was adopted to improve resource utilization and energy efficiency.

\subsection{Resource Utilization}
Fig.~\ref{resource} compares the PL resource utilization of the static and proposed DPR implementations. In the DPR architecture, the resources available for application deployment are constrained by the predefined PR regions, whose resource allocations are summarized in Table~\ref{PR_resource}. Compared with the static design implementation, the proposed dual-slot DPR system achieves a 7$\times$ reduction in LUT utilization. Similarly, BRAM, FF and DSP utilization are reduced by 2$\times$, 3$\times$ and 2.4$\times$, respectively even when each resource is taken at its maximum usage across all layer configurations.

The reduced resource footprint provides two important benefits. First, restricting the active hardware footprint reduces the amount of PL resources required at a given time, contributing to the lower PL power consumption observed for the DPR implementation. Second, the remaining PL resources outside the pre-allocated PR regions can be allocated to additional hardware accelerators or applications. This provides an opportunity to support multiple on-board processing tasks concurrently while retaining the ability to dynamically reconfigure individual PR regions.



\begin{figure}[t]
\centering
\begin{tikzpicture}
\begin{axis}[
    ybar=2pt,
    width=\columnwidth,
    height=5.2cm,
    bar width=7pt,
    legend image code/.code={
        \draw[#1] (0cm,-0.1cm) rectangle (0.3cm,0.1cm);
    },
    ymin=0,
    ymax=90,
    ytick={0,20,40,60,80},
    ylabel={Resource utilization (\%)},
    ylabel style={font=\footnotesize\bfseries},
    symbolic x coords={LUT,BRAM,FF,DSP},
    xtick=data,
    enlarge x limits=0.18,
    font=\footnotesize,
    axis line style={black, line width=0.4pt},
    tick style={black, line width=0.4pt},
    tick align=outside,
    xtick style={draw=none},
    ymajorgrids=true,
    grid style={gray!20, line width=0.25pt},
    scaled y ticks=false,
    legend style={
        at={(0.98,0.98)},
        anchor=north east,
        font=\scriptsize,
        draw=none,
        fill=white,
        inner sep=2pt,
        cells={anchor=west}
    },
    nodes near coords,
    nodes near coords style={
        font=\scriptsize,
        /pgf/number format/fixed,
        /pgf/number format/precision=0,
        inner sep=1pt
    },
    point meta=y,
    axis lines=box,
    ytick pos=left,
    yticklabel pos=left
]

\addplot[
    fill=black,
    draw=black,
    line width=0.35pt
] coordinates {
    (LUT,82) (BRAM,48) (FF,24) (DSP,51)
};

\addplot[
    fill=gray!60,
    draw=black,
    line width=0.35pt
] coordinates {
    (LUT,12) (BRAM,23) (FF,8) (DSP,21)
};

\legend{Static Design,Dual Slot}

\end{axis}
\end{tikzpicture}
\caption{Comparison of PL resource utilization (\%)
between static and dual-slot designs. Dual-slot values
represent the maximum utilization of each resource
across all layer configurations.}
\label{resource}
\end{figure}

\subsection{Classification Performance}
Tables \ref{tab:confusion_matrix} and \ref{tab:class_performance} compare the classification performance of the CNN in software and hardware. The 32-bit floating-point software implementation achieves higher precision and overall accuracy, whereas the 16-bit fixed-point FPGA implementation achieves higher recall. This variation indicates that fixed-point quantization alters the classification behavior of the network, resulting in a different precision--recall trade-off.

\subsection{Power \& Energy Efficiency}
Fig.{\ref{Power}} compares the measured inference time, estimated PL power consumption, and energy consumption of the static, single-slot DPR, and dual-slot DPR architectures for a batch size of 32 tiles. The power values were obtained from the Vivado post-implementation power estimates for each design, and the energy estimates include the DMA intervals. Each architecture was evaluated over its supported operating-frequency range, from 100~MHz up to its maximum achievable clock frequency. The static implementation achieves the lowest inference time of 1.665~s at its maximum operating frequency of 130~MHz; however, it also exhibits the highest estimated PL power consumption of 1308~mW. The single-slot DPR implementation requires 2.2106~s at 200~MHz with an estimated PL power consumption of 419~mW. In comparison, the proposed dual-slot DPR architecture achieves an inference time of 1.7979~s at 200~MHz with an estimated PL power consumption of 476~mW.

Compared with the static design, the dual-slot DPR architecture therefore reduces the estimated PL power consumption by approximately 63.6\%, while increasing the inference time by only 8.0\%. Based on the estimated PL power and measured inference time, the corresponding PL energy consumption decreases from approximately 2.18~J (0.0680 J/Tile) for the static design to 0.86~J (0.0267 J/Tile) for the dual-slot DPR implementation, representing an energy reduction of approximately 60.7\%. These results indicate that the dual-slot architecture provides a favorable trade-off between inference latency and energy consumption.

\subsection{Effect of Batch Size on Reconfiguration Overhead}
The impact of reconfiguration overhead was further evaluated by varying the number of tiles processed per batch, as shown in Fig.~\ref{fig:inference_time}. For small batch sizes, the DPR implementations incur a higher average processing time due to the reconfiguration overhead. As the number of tiles per batch increases, this fixed overhead is amortized over a larger number of tile computations, thereby reducing its contribution to the average processing time per tile. Consequently, the performance gap between the static and DPR-based implementations decreases with increasing batch size, demonstrating the importance of batching for efficiently exploiting dynamic partial reconfiguration.


\input{power-energy-plot.tex}


\input{batching}

\begin{table}[!t]
\centering
\caption{Confusion Matrix for Testing dataset evaluation}
\label{tab:confusion_matrix}
\begin{tabular}{|c|c|c|c|c|}
\hline
\textbf{} & \textbf{TP} & \textbf{TN} & \textbf{FP} & \textbf{FN} \\
\hline\hline
Software (Baseline) & 315 & 360 & 45 & 20 \\
\hline
FPGA & 320 & 322 & 83 & 15 \\
\hline
\end{tabular}
\end{table}

\begin{table}[!t]
\centering
\caption{Classification Performance Metrics on Testing Dataset}
\label{tab:class_performance}
\resizebox{\columnwidth}{!}{%
\begin{tabular}{|c|c|c|c|c|}
\hline
\textbf{Platform} & \textbf{Acc.} & \textbf{Prec.} & \textbf{Rec.} & \textbf{F1} \\
\hline\hline
Software (Baseline) & 0.912 & 0.875 & 0.940 & 0.906 \\
\hline
FPGA & 0.867 & 0.794 & 0.955 & 0.867 \\
\hline
\end{tabular}
}
\end{table}

\section{Conclusions}
\label{sec:conclusions}
In this paper, we presented a dynamically reconfigurable FPGA accelerator for autonomous imaging satellites, using marine vessel classification as an illustrative application. The proposed accelerator comprises two heterogeneous Dynamic Partial Reconfiguration (DPR) regions, with task-to-slot allocation performed by an optimization-based slot allocator to the heterogeneous Big/Small slot architecture. Results obtained through hardware implementation demonstrate that the proposed dual-slot accelerator achieves inference time with 8.0\% increase compared to a conventional static design while reducing estimated PL power by 2.75$\times$. Compared with the static design, our experimental validation shows that the dual-slot DPR-based approach achieves about 60.7\% reduction in energy per tile for a batch of 32 tiles. This improvement is achieved through the execution of sub-tasks on smaller reconfigurable regions, enabling more efficient hardware resource utilization.

Beyond power savings, the proposed DPR framework supports in-orbit hardware reconfiguration, allowing selected FPGA regions to be upgraded or repurposed while the remainder of the system continues operating uninterrupted. This capability enhances mission adaptability and extends the computational capability of small satellites operating under stringent SWaP-C limitations. Our results demonstrate the feasibility of a practical pathway toward scalable, power-efficient, and adaptive edge compute engines for next-generation autonomous satellite missions. As an immediate extension, more complex applications \cite{guo2024overlay,coca2023fpga,cosmas2020utilization} will be evaluated by executing them concurrently to understand the trade-off between throughput and power better, thereby improving hardware adaptability to diverse mission requirements.

\acknowledgements 
The research is supported by the Ministry of Education, Singapore under its Academic Research Fund Tier 1 (FY2026).

The authors used ChatGPT and Claude, developed by OpenAI and Anthropic respectively, to assist in generating and debugging HLS codes for CNN Kernels, grammar checking, language polishing, and improving the clarity of the manuscript. The technical content, analysis, results, and conclusions were developed and verified by the authors.

\bibliographystyle{IEEEtran}
\bibliography{references}




\raggedbottom
\end{document}

%% file: pr-flow.tex
\begin{figure}[t]
\centering
\begingroup
\normalfont\footnotesize\unboldmath
\begin{adjustbox}{max width=\columnwidth}
\begin{tikzpicture}[
    font=\footnotesize,
    every node/.style={align=center,text=black},
    prblock/.style={
        rectangle,rounded corners=2pt,
        draw=black,fill=white,line width=0.4pt,
        text width=3.05cm,minimum height=0.8cm,
        inner sep=3pt
    },
    prterminal/.style={
        ellipse,draw=black,fill=white,line width=0.4pt,
        text width=2.65cm,minimum height=0.8cm,
        inner sep=2pt
    },
    prdecision/.style={
        diamond,aspect=1.8,draw=black,fill=white,
        line width=0.4pt,text width=2.6cm,
        inner sep=1pt
    },
    prarrow/.style={
        -{Triangle[length=1.8mm,width=1.3mm]},
        draw=black,line width=0.4pt
    },
    prbranch/.style={font=\scriptsize,inner sep=2pt}
]

\node[prterminal] (initial) at (0,0)
    {Initial PL configuration};

\node[prblock] (input) at (0,-1.25)
    {Load input data};

\node[prdecision] (completed) at (0,-3.25)
    {Completed processing\\the input for\\current layer(s)?};

\node[prblock] (store) at (0,-6.0)
    {Move intermediate features to off-chip memory};

\node[prdecision,text width=2.4cm] (intermediate) at (0,-8.15)
    {Are these results of intermediate layer(s)?};

\node[prterminal,text width=0.8cm,minimum width=1.2cm]
    (end) at (3.95,-8.15) {End};

\node[prblock] (load) at (0,-10.35)
    {Load partial bitstreams of the next layer(s) through PCAP};

\node[prblock] (read) at (0,-11.95)
    {Read the preceding intermediate features to the PL};

\node[prblock] (process) at (0,-13.55)
    {Process the input to the subsequent layer};

\draw[prarrow] (initial.south) -- (input.north);
\draw[prarrow] (input.south) -- (completed.north);

\draw[prarrow] (completed.south)
    -- ++(0,-0.35)
    -| ([xshift=-0.55cm]completed.west)
    -- node[prbranch,above] {No} (completed.west);

\draw[prarrow] (completed.south)
    -- node[prbranch,right,pos=0.7] {Yes} (store.north);

\draw[prarrow] (store.south) -- (intermediate.north);

\draw[prarrow] (intermediate.east)
    -- node[prbranch,above] {No} (end.west);

\draw[prarrow] (intermediate.south)
    -- node[prbranch,right] {Yes} (load.north);

\draw[prarrow] (load.south) -- (read.north);
\draw[prarrow] (read.south) -- (process.north);

\draw[prarrow] (process.west)
    -- (-3.6,-13.55)
    |- (store.west);

\end{tikzpicture}
\end{adjustbox}
\endgroup
\caption{Flowchart representing DPR flow to run the CNN.}
\label{fig:dpr_flow}
\end{figure}

%% file: 2PR_reconfig.tex
%
\begin{figure*}[t]
\centering
\begingroup
\normalfont\footnotesize\unboldmath

\definecolor{sysDDRfill}{HTML}{FFE6CC}
\definecolor{sysDDRline}{HTML}{D79B00}
\definecolor{sysSDfill}{HTML}{F8CECC}
\definecolor{sysSDline}{HTML}{B85450}
\definecolor{sysStorage}{HTML}{BAC8D3}
\definecolor{sysStorageLine}{HTML}{23445D}
\definecolor{sysBlue}{HTML}{DAE8FC}
\definecolor{sysBlueDark}{HTML}{7EA6E0}
\definecolor{sysBlueLine}{HTML}{6C8EBF}
\definecolor{sysYellow}{HTML}{FFF2CC}
\definecolor{sysYellowDark}{HTML}{FFD966}
\definecolor{sysYellowLine}{HTML}{D6B656}

\begin{adjustbox}{max width=\textwidth}
\begin{tikzpicture}[
    x=0.018cm,y=-0.018cm,
    font=\footnotesize,
    every node/.style={text=black,align=center},
    sysBlock/.style={
        rectangle,rounded corners=2pt,
        draw=black,fill=white,line width=0.4pt,
        font=\footnotesize\bfseries,inner sep=2pt
    },
    sysRegion/.style={
        draw=black,line width=0.4pt,
        dash pattern=on 3pt off 3pt
    },
    sysData/.style={
        {Triangle[length=1.5mm,width=1.1mm]}-{Triangle[length=1.5mm,width=1.1mm]},
        draw=black,line width=0.5pt
    },
    sysControl/.style={
        -{Triangle[length=1.6mm,width=1.1mm]},
        draw=red,line width=0.65pt,
        dash pattern=on 0.7pt off 1.4pt
    }
]

\draw[sysRegion,rounded corners=3pt,
      draw=sysDDRline,fill=sysDDRfill]
    (213,304) rectangle (333,434);

\draw[sysRegion,rounded corners=3pt,
      draw=sysSDline,fill=sysSDfill]
    (213,479) rectangle (333,609);

\draw[sysRegion,fill=white]
    (364,304) rectangle (670,610);

\draw[draw=sysStorageLine,fill=sysStorage,line width=0.4pt]
    (689,303) rectangle (1089,610);

\draw[sysRegion,rounded corners=3pt]
    (699,309) rectangle (1079,490);

\draw[sysRegion,rounded corners=3pt]
    (699,501.75) rectangle (1079,601.75);

\node[sysBlock,
    minimum width=1.98cm,minimum height=0.27cm,
    inner sep=0pt,
    font=\fontsize{6.5}{7.5}\selectfont\bfseries,
    draw=sysStorageLine,fill=sysStorage]
    (bitstreamOne) at (273,331.5) {Partial Bitstream 1};

\node[sysBlock,
    minimum width=1.98cm,minimum height=0.27cm,
    inner sep=0pt,
    font=\fontsize{6.5}{7.5}\selectfont\bfseries,
    draw=sysStorageLine,fill=sysStorage]
    (bitstreamTwo) at (273,351.5) {Partial Bitstream 2};

\node[font=\footnotesize\bfseries] at (273,419) {DDR3};

\node[cylinder,shape border rotate=90,aspect=0.25,
    draw=sysStorageLine,fill=sysStorage,line width=0.4pt,
    minimum width=1.89cm,minimum height=1.08cm,
    text width=1.55cm,inner sep=1pt,
    font=\scriptsize\bfseries]
    (sdBitstreams) at (273,523) {Partial\\Bitstreams};

\node[font=\footnotesize\bfseries] at (273,579) {SD card};

\node[sysBlock,minimum width=4.446cm,minimum height=0.9cm]
    (memoryController) at (519.5,349) {Memory controller};

\node[sysBlock,minimum width=4.446cm,minimum height=0.9cm]
    (amba) at (519,429) {AMBA};

\node[sysBlock,minimum width=2.34cm,minimum height=1.26cm,
    top color=sysBlue,bottom color=sysBlueDark,
    draw=sysBlueLine,text width=2.1cm]
    (processor) at (457,544.5) {ARM Cortex A53\\Processor};

\node[sysBlock,minimum width=1.62cm,minimum height=1.548cm,
    top color=sysYellow,bottom color=sysYellowDark,
    draw=sysYellowLine]
    (pcap) at (594,544.75) {PCAP};

\node[font=\footnotesize\bfseries] at (517,625) {PS};

\node[sysBlock,minimum width=2.16cm,minimum height=1.08cm,
    draw=sysBlueLine,fill=sysBlue]
    (dma) at (889,344) {AXI-DMA};

\node[sysBlock,minimum width=1.98cm,minimum height=1.008cm,
    draw=sysBlueLine,fill=sysBlue,text width=1.8cm]
    (streamSwitch) at (889,432) {AXI4-Stream\\Switch};

\node[sysBlock,minimum width=1.26cm,minimum height=0.738cm,
    draw=sysYellowLine,fill=sysYellow,
    font=\scriptsize\bfseries,inner sep=1pt]
    (smallSlot) at (775,544) {Small Slot};

\node[sysBlock,minimum width=1.818cm,minimum height=0.909cm,
    draw=sysYellowLine,fill=sysYellow]
    (bigSlot) at (1000.5,544) {Big Slot};

\node[font=\scriptsize\itshape] at (889,480) {Static Region};
\node[font=\scriptsize\itshape] at (889,586.75)
    {Reconfigurable region};
\node[font=\footnotesize\bfseries] at (889,625) {PL};


\draw[sysData] (333,349) -- (memoryController.west);

\draw[sysData] (333,544.5) -- (processor.west);

\draw[sysData] (memoryController.south) -- (amba.north);

\draw[sysData] (processor.north) -- (457,454);
\draw[sysData] (pcap.north) -- (594,454);

\draw[sysData] (processor.east) -- (pcap.west);

\draw[sysData] (dma.south) -- (streamSwitch.north);

\draw[sysData] (streamSwitch.west)
    -- (775,432) -- (smallSlot.north);
\draw[sysData] (streamSwitch.east)
    -- (1000.5,432) -- (bigSlot.north);

\draw[sysControl] (pcap.east) -- (smallSlot.west);
\draw[sysControl] (660,544.75)
    -- (660,570) -- (870,570) |- (bigSlot.west);

\end{tikzpicture}
\end{adjustbox}
\endgroup

\caption{Proposed reconfigurable system design.}
\label{fig:system_architecture}
\end{figure*}

%% file: power-energy-plot.tex
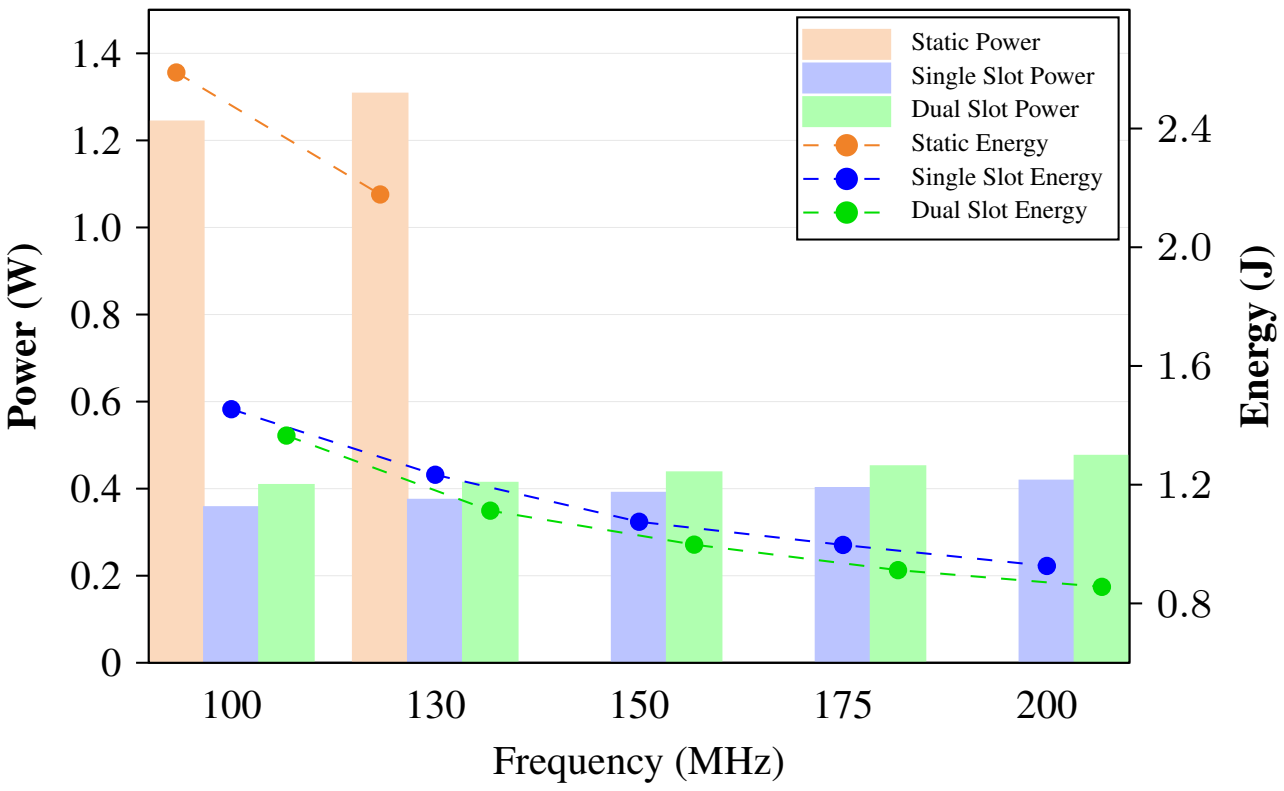
\begin{figure}[t]
\centering
\begingroup

\pgfplotsset{compat=1.18}
\color{black}
\normalfont\footnotesize\unboldmath

\definecolor{peStaticPower}{HTML}{FBD9BD}
\definecolor{peSinglePower}{HTML}{BBC4FF}
\definecolor{peDualPower}{HTML}{B0FFB0}
\definecolor{peStaticEnergy}{HTML}{F08228}
\definecolor{peSingleEnergy}{HTML}{0000FF}
\definecolor{peDualEnergy}{HTML}{00DC00}

\pgfmathsetlengthmacro{\peWidth}{\columnwidth-1.8cm}
\pgfmathsetlengthmacro{\peHeight}{0.66588*\peWidth}

\pgfmathsetlengthmacro{\peBarWidth}{0.27/4.81*\peWidth}

\begin{adjustbox}{max width=\columnwidth}
\begin{tikzpicture}[color=black]

\pgfplotsset{set layers=standard}

\pgfplotsset{
  peCommon/.style={
    scale only axis,
    width=\peWidth,
    height=\peHeight,
    xmin=0.595,
    xmax=5.405,
    enlarge x limits=false,
    xtick={1,2,3,4,5},
    xticklabels={100,130,150,175,200},
    tick align=outside,
    major tick length=2.5pt,
    scaled ticks=false,
    /pgf/number format/1000 sep={},
    axis line style={
      draw=black,
      line width=0.4pt,
      /pgfplots/on layer=axis foreground
    },
    tick style={
      draw=black,
      line width=0.4pt,
      /pgfplots/on layer=axis foreground
    },
    label style={
      text=black,
      font=\normalfont\footnotesize\bfseries,
      /pgfplots/on layer=axis descriptions
    },
    tick label style={
      font=\normalfont\footnotesize\unboldmath,
      text=black,
      /pgfplots/on layer=axis tick labels
    }
  },
  peBar/.style={
    ybar,
    bar width=\peBarWidth,
    bar shift=0pt,
    line width=0.3pt,
    forget plot
  },
  peLine/.style={
    dashed,
    line width=0.4pt,
    mark=*,
    mark size=1.6pt,
    forget plot
  }
}

\begin{axis}[
  peCommon,
  name=pePowerAxis,
  axis x line*=box,
  axis y line*=left,
  xtick pos=bottom,
  xtick style={draw=none},
  ytick pos=left,
  ymin=0,
  ymax=1500,
  ytick={0,200,...,1400},
  yticklabels={0,0.2,0.4,0.6,0.8,1.0,1.2,1.4},
  xlabel={Frequency (MHz)},
  ylabel={Power (W)},
  xlabel style={font=\normalfont\footnotesize\unboldmath},
  ylabel style={font=\footnotesize\bfseries},
  ymajorgrids=true,
  grid style={
    draw=gray!18,
    line width=0.2pt,
    /pgfplots/on layer=axis grid
  },
  legend style={
    at={(0.99,0.99)},
    anchor=north east,
    font=\tiny,
    text=black,
    legend cell align=left,
    draw=black,
    fill=white,
    inner sep=1pt,
    row sep=-2pt,
    column sep=2pt
  }
]

\addplot[
  peBar,
  color=peStaticPower,
  draw=peStaticPower,
  fill=peStaticPower
] coordinates {
  (0.73,1244)
  (1.73,1308)
};

\addplot[
  peBar,
  color=peSinglePower,
  draw=peSinglePower,
  fill=peSinglePower
] coordinates {
  (1,358)
  (2,375)
  (3,391)
  (4,402)
  (5,419)
};

\addplot[
  peBar,
  color=peDualPower,
  draw=peDualPower,
  fill=peDualPower
] coordinates {
  (1.27,409)
  (2.27,414)
  (3.27,438)
  (4.27,452)
  (5.27,476)
};

\addlegendimage{
  area legend,
  color=peStaticPower,
  draw=peStaticPower,
  fill=peStaticPower
}
\addlegendentry{Static Power}

\addlegendimage{
  area legend,
  color=peSinglePower,
  draw=peSinglePower,
  fill=peSinglePower
}
\addlegendentry{Single Slot Power}

\addlegendimage{
  area legend,
  color=peDualPower,
  draw=peDualPower,
  fill=peDualPower
}
\addlegendentry{Dual Slot Power}

\addlegendimage{
  color=peStaticEnergy,
  draw=peStaticEnergy,
  dashed,
  mark=*,
  mark options={
    solid,
    draw=peStaticEnergy,
    fill=peStaticEnergy
  }
}
\addlegendentry{Static Energy}

\addlegendimage{
  color=peSingleEnergy,
  draw=peSingleEnergy,
  dashed,
  mark=*,
  mark options={
    solid,
    draw=peSingleEnergy,
    fill=peSingleEnergy
  }
}
\addlegendentry{Single Slot Energy}

\addlegendimage{
  color=peDualEnergy,
  draw=peDualEnergy,
  dashed,
  mark=*,
  mark options={
    solid,
    draw=peDualEnergy,
    fill=peDualEnergy
  }
}
\addlegendentry{Dual Slot Energy}

\end{axis}

\begin{axis}[
  peCommon,
  axis x line=none,
  axis y line*=right,
  ytick pos=right,
  ymin=0.6,
  ymax=2.8,
  ytick={0.8,1.2,1.6,2.0,2.4},
  ylabel={Energy (J)},
  ylabel style={font=\footnotesize\bfseries},
  yticklabel style={
    font=\normalfont\footnotesize\unboldmath,
    text=black,
    /pgfplots/on layer=axis tick labels,
    /pgf/number format/fixed,
    /pgf/number format/precision=1,
    /pgf/number format/fixed zerofill
  }
]

\addplot[
  peLine,
  color=peStaticEnergy,
  draw=peStaticEnergy,
  mark options={
    solid,
    draw=peStaticEnergy,
    fill=peStaticEnergy
  }
] coordinates {
  (0.73,2.5888)
  (1.73,2.1778)
};

\addplot[
  peLine,
  color=peSingleEnergy,
  draw=peSingleEnergy,
  mark options={
    solid,
    draw=peSingleEnergy,
    fill=peSingleEnergy
  }
] coordinates {
  (1,1.4543)
  (2,1.2335)
  (3,1.0751)
  (4,0.997)
  (5,0.9262)
};

\addplot[
  peLine,
  color=peDualEnergy,
  draw=peDualEnergy,
  mark options={
    solid,
    draw=peDualEnergy,
    fill=peDualEnergy
  }
] coordinates {
  (1.27,1.3655)
  (2.27,1.1125)
  (3.27,0.998)
  (4.27,0.9121)
  (5.27,0.8558)
};

\end{axis}

\begin{pgfonlayer}{axis foreground}
  \draw[draw=black,line width=0.4pt,line join=miter]
    (pePowerAxis.south west)
    rectangle
    (pePowerAxis.north east);
\end{pgfonlayer}

\end{tikzpicture}
\end{adjustbox}

\endgroup

\caption{Power and Energy versus frequency relation for different hardware configurations.}
\label{Power}
\end{figure}

%% file: batching.tex
\begin{figure}[t]
\centering
\begingroup

\pgfplotsset{compat=1.18}
\color{black}
\normalfont\footnotesize\unboldmath

\definecolor{itSingle}{HTML}{505050}
\definecolor{itDual}{HTML}{1A70E8}
\definecolor{itStatic}{HTML}{FF0000}

\pgfmathsetlengthmacro{\itWidth}{\columnwidth-1.6cm}
\pgfmathsetlengthmacro{\itHeight}{0.72*\itWidth}

\begin{adjustbox}{max width=\columnwidth}
\begin{tikzpicture}[color=black]
\begin{axis}[
    scale only axis,
    width=\itWidth,
    height=\itHeight,
    xmin=-3,
    xmax=132,
    xtick={1,8,16,32,64,128},
    xticklabels={1,8,16,32,64,128},
    ymin=0.045,
    ymax=0.11,
    ytick={0.05,0.06,0.07,0.08,0.09,0.10,0.11},
    scaled ticks=false,
    xlabel={No. of Tiles},
    ylabel={Inference time per tile (s)},
    font=\footnotesize,
    xlabel style={
        font=\normalfont\footnotesize\unboldmath
    },
    ylabel style={
        font=\normalfont\footnotesize\bfseries
    },
    tick label style={
        font=\normalfont\footnotesize\unboldmath
    },
    yticklabel style={
        font=\normalfont\footnotesize\unboldmath,
        /pgf/number format/fixed,
        /pgf/number format/precision=2,
        /pgf/number format/fixed zerofill
    },
    axis lines=box,
    axis on top=true,
    axis line style={
        draw=black,
        line width=0.4pt
    },
    xtick pos=bottom,
    xtick style={draw=none},
    ytick pos=left,
    tick align=outside,
    major tick length=2.5pt,
    tick style={
        draw=black,
        line width=0.4pt
    },
    xmajorgrids=true,
    ymajorgrids=true,
    grid style={
        draw=gray!25,
        line width=0.25pt
    },
    legend style={
        at={(0.98,0.98)},
        anchor=north east,
        font=\normalfont\tiny\unboldmath,
        text=black,
        draw=black,
        line width=0.3pt,
        fill=white,
        inner sep=2pt,
        row sep=-1pt,
        legend cell align=left
    }
]

\addplot[
    color=itSingle,
    line width=0.65pt,
    mark=square*,
    mark size=1.8pt,
    mark options={
        solid,
        draw=itSingle,
        fill=itSingle
    }
] coordinates {
    (1,0.1042)
    (8,0.0724875)
    (16,0.07021875)
    (32,0.069078125)
    (64,0.068514063)
    (128,0.068232031)
};
\addlegendentry{Single Slot @ 200 MHz}

\addplot[
    color=itDual,
    line width=0.65pt,
    mark=triangle*,
    mark size=2.2pt,
    mark options={
        solid,
        draw=itDual,
        fill=itDual
    }
] coordinates {
    (1,0.086)
    (8,0.0590625)
    (16,0.05714375)
    (32,0.05716875)
    (64,0.05570625)
    (128,0.055465625)
};
\addlegendentry{Dual Slot @ 200 MHz}

\addplot[
    color=itStatic,
    line width=0.65pt,
    mark=triangle*,
    mark size=2.2pt,
    mark options={
        solid,
        rotate=180,
        draw=itStatic,
        fill=itStatic
    }
] coordinates {
    (1,0.05203)
    (8,0.05203)
    (16,0.05203)
    (32,0.05203)
    (64,0.05203)
    (128,0.05203)
};
\addlegendentry{Static Design @ 130 MHz}

\end{axis}
\end{tikzpicture}
\end{adjustbox}

\endgroup

\caption{Evaluation of processing time per tile with varying number of tiles batched.}
\label{fig:inference_time}
\end{figure}
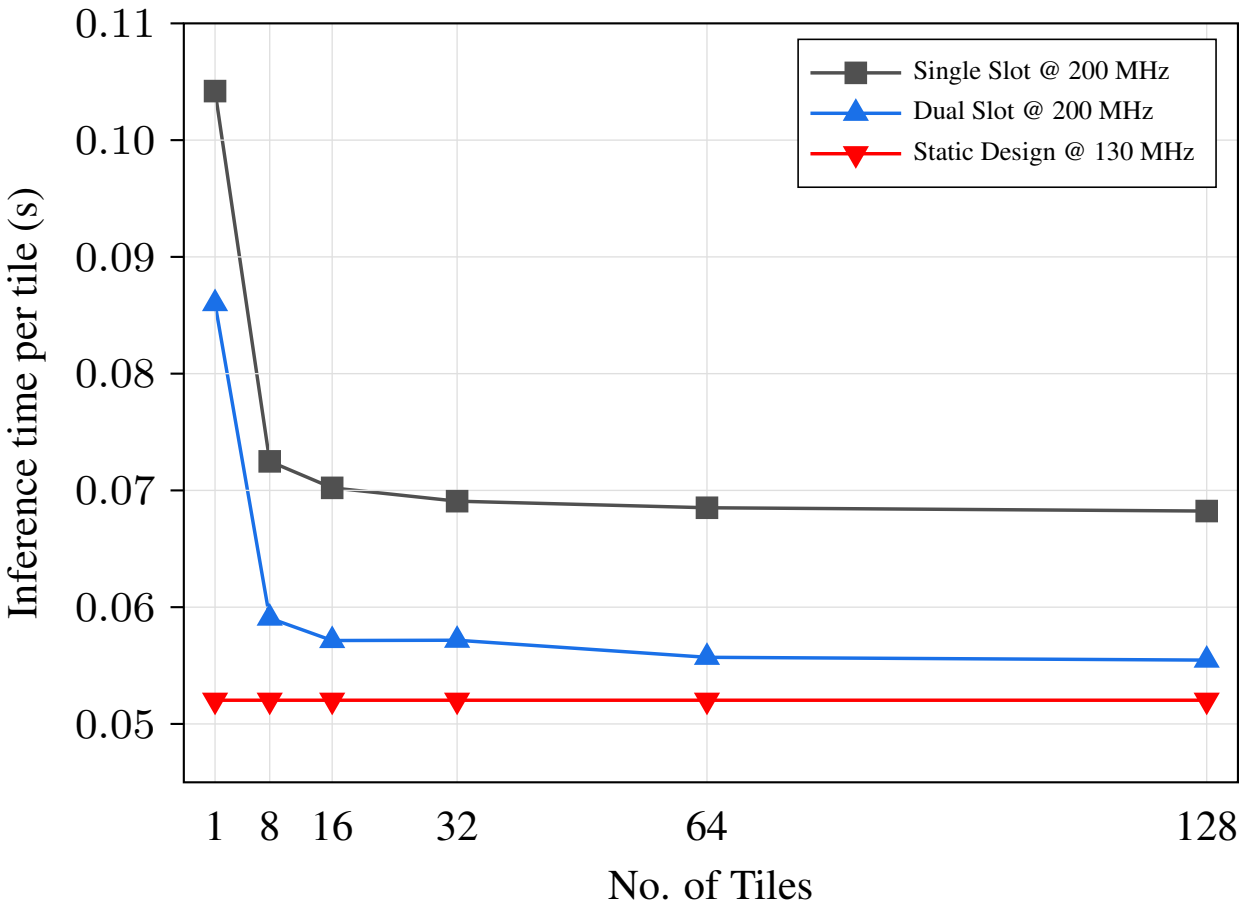